# Decoding Clinical Trial Results through High-Order Interactions via Quantum Machine Learning

**Arturo Loaiza-Bonilla[1,2] , Michael Kubal[3] , Thomas Lubinski[3] and Sonika Johri[3]**

1 Massive Bio, Inc., New York, NY, USA

2 St. Luke’s University Health Network, Bethlehem, PA, USA

3 Cascade Quantum, Inc. USA

*Correspondence to: Arturo Loaiza-Bonilla (arturolb@massivebio.com)*

**Keywords:** *quantum machine learning; clinical trial analytics; drug response and toxicity prediction; explainable artificial intelligence; precision oncology*

## Abstract

Clinical trial outcomes depend on complex relationships among patient characteristics, molecular markers, and treatment-related factors. Identifying these relationships can provide important insights into why some patients respond favorably to treatment while others experience adverse reactions. We describe a proof-of-concept study using the Red Cedar quantum machine learning (QML) framework to identify high-order feature interactions in a synthetic clinical trial dataset. We demonstrate that these interactions can be efficiently obtained via applying a clustering procedure to the Fourier spectrum of a trained QML model. These results illustrate that QML can offer insights beyond predicting outcomes by generating data-driven hypotheses about the relationships driving those predictions. They also provide a basis for using QML for retrospective analysis of real clinical trial data, where applying these methods may help identify previously unrecognized relationships among patient characteristics and treatment outcomes, potentially guiding patient selection and clinical trial design.

## Introduction

Advances in biomedical research and classical machine learning have greatly improved our ability to analyze clinical data and identify factors that influence treatment outcomes [1-3]. However, important challenges remain, particularly when data are sparse or the underlying relationships are only partially understood [4-6]. Determining which combinations of patient characteristics, molecular markers, and treatment-related factors may have contributed to observed outcomes remains a difficult problem [7-10].

The relationships that influence treatment response or adverse reactions may involve combinations of features that are not apparent when individual factors are considered separately. Quantum computing and quantum machine learning (QML) offer a novel approach to identifying these high-order interactions through a different representational and optimization paradigm [11, 12, 13], which could provide valuable insights into clinical trial outcomes, which in turn could be used to guide patient selection and clinical trial design.

In this work, we present an initial, simulator-based proof-of-concept exploring the use of QML to identify feature interactions to explain observed clinical trial outcomes. We use the Red Cedar framework for two reasons. First, its quantum machine learning algorithm incorporates novel techniques for efficient data encoding, model parameter optimization, and modular subnetwork stacking for scalability[13]. Second, it offers a capability based on quantum Fourier expansion that can help identify high-order relationships among features that may influence treatment outcomes[11].

Instead of only using QML for prediction, our central argument is that we can also use QML models for generating hypotheses about patient response phenotypes encountered during clinical trials. The results of our study are encouraging. Using a synthetic dataset with known multi-feature relationships, the Red Cedar methods successfully recovered the interactions responsible for the modeled outcomes. This provides initial evidence that the approach can work as intended and motivates further investigation using more complex, real clinical trial datasets to determine whether it can uncover previously unrecognized relationships.

Furthermore, prior data-driven retrospective trial analyses demonstrate the potential for identifying predictive patterns across heterogeneous patient cohorts, setting a strong precedent for using advanced algorithmic approaches in this domain.

The remainder of this paper describes the Red Cedar techniques, presents the methods and results of the proof-of-concept study, and discusses opportunities for further investigation using real clinical trial data.

## Red Cedar QML Framework within a Clinical Trial Retrospective Workflow

Quantum machine learning utilizes quantum computers to solve learning problems. Much like conventional machine learning, a quantum model can learn from data to make predictions or generate samples that have desired properties. Quantum models have unique properties that are hard to replicate with classical learning methods, including deep learning. For instance, within Red Cedar, we have demonstrated that quantum models can use superposition to identify higher-order interactions between features via quantum Fourier sampling methods that reveal structural properties of learned functions [11, 13].

Figure 1 illustrates how the Red Cedar quantum machine learning framework can be integrated into a larger biomedical analysis workflow. The collection, preparation, and initial processing of clinical and molecular data are handled by a classical computing front end. Data from sources such as electronic health records, clinical trial registries, molecular assays, and other clinical records are standardized and processed to extract a large pool of candidate features. These may include information from text, images, and longitudinal patient records, which can be transformed into compact representations suitable for quantum processing.

The resulting features are then encoded and used to train a quantum model, which is subsequently analyzed to identify candidate feature interactions. These interactions can then be evaluated using classical methods, including searches of clinical evidence, scientific literature, and other relevant sources. This combination of classical and quantum methods provides a practical approach to generating and evaluating hypotheses about the factors that may influence treatment outcomes [12,13,14].

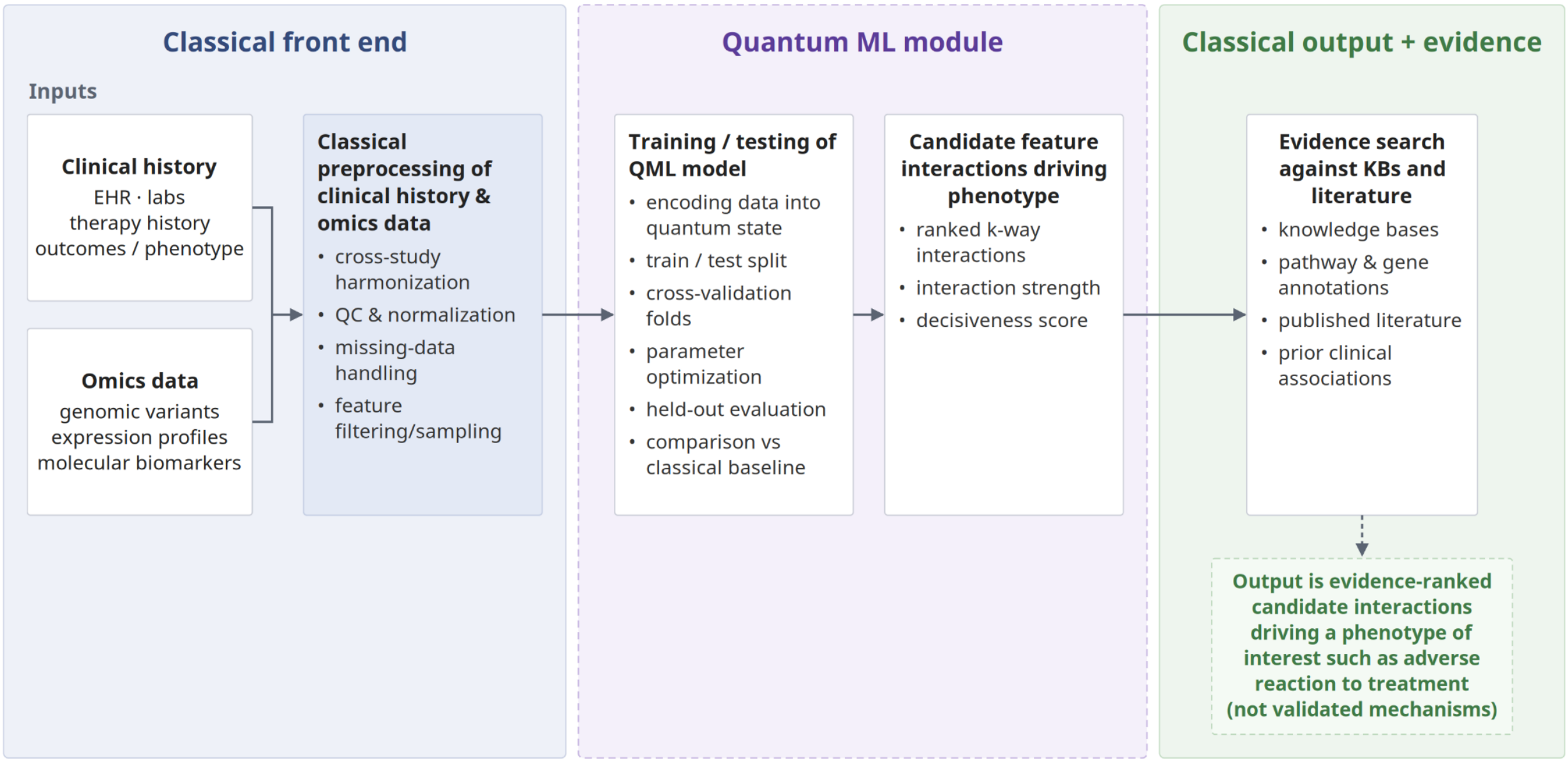

**Figure 1: Integrated classical and quantum workflow.** Classical computing handles data collection, preparation, and preprocessing. The Red Cedar QML framework encodes the prepared features, trains the quantum model, and analyzes its predictions to identify candidate higher-order feature interactions. These candidate interactions can then be evaluated using classical methods and supporting evidence from other sources.

Within this workflow, the Red Cedar QML framework combines four capabilities: *encode*, *search*, *build*, and *explain* [13,15,16].

The *encode* stage prepares high-dimensional clinical and biological data for quantum processing through either dimensionality reduction or the selection of smaller feature subsets, with separate models trained on each subset. In either case, features are discretized into binary representations and mapped to computational basis states of a qubit register using bit-bit encoding [2, 3]. This flexibility is particularly important in biomedical applications, where the number of features may exceed the available qubit capacity.

The *search* stage trains the quantum model by adjusting parameters one coordinate at a time, using analytical updates based on the specific trigonometric structure of parameterized quantum operations. This approach avoids reliance on conventional global optimizers and backpropagation [3].

The *build* stage supports scalability by using smaller trained quantum circuits to initialize larger models, reducing the need to train increasingly complex circuits from scratch.

The *explain* stage analyzes the learned model using a quantum Fourier expansion over the encoded Boolean feature space [11]. Candidate feature interactions identified through this analysis are then combined using a clustering-and-closure process to identify relationships that may influence the model's predictions. These relationships provide hypotheses for subsequent evaluation against the published literature, knowledge bases and/or experimental studies.

The framework provides a user-friendly interface for life sciences practitioners that abstracts away the need to understand and tune the low-level details of quantum computer programming. It also provides an efficient mapping to several open-source or commercially available quantum simulators running on CPUs or GPUs, and quantum hardware devices, enabling a seamless connection to the most suitable backend for the learning task.

## Proof-of-Concept: Interaction Recovery for a Synthetic Clinical Trial Retrospective

We demonstrate our approach using a synthetic dataset designed to resemble clinical trial results, in which high-order feature interactions are embedded that determine the outcomes. While these interactions are known to us ahead of time, they are not used within the workflow. This allows us to test whether the QML framework can recover those interactions.

For this proof-of-concept study, the feature set was first discretized for loading into a qubit register and a quantum model was trained with a prespecified computational budget on a quantum simulator. The model was validated on test cases not previously used in training or feature selection. Next, an efficient Fourier decomposition of the trained model was performed. Finally, a clustering-and-closure procedure identified candidate interactions between input features that the fitted model associates with a specific phenotype l [11].

Our synthetic dataset consists of ten independently randomly generated features, with all values normalized between 0 and 1. These could, for instance, represent: (1) age, (2) prior chemotherapy, (3) metabolic tumor volume, (4) immune checkpoint cycles, (5) viral load, (6) tumor mutational burden, (7) radiation therapy, (8) microsatellite instability status, (9) blood pressure, and (10) VO2 max.

The binary phenotype, representing either "no adverse reaction" or "adverse reaction occurred," is recorded as 0 or 1, respectively. The normalized feature values are randomly generated before a deterministic rule set is applied to determine the clinical outcome. If the criteria for either rule are met, the phenotype is set to 1 (adverse reaction); otherwise, it is set to 0 (no adverse reaction).

The synthetic dataset includes two rules that can produce an adverse reaction. The first represents a three-way feature interaction: prior chemotherapy < 0.50 AND immune checkpoint cycles > 0.50 AND tumor mutational burden > 0.50. The second represents a two-way interaction: age > 0.50 AND viral load > 0.50. Samples that obey both rules are removed, reflecting that real patients are unlikely to have two pathways that are simultaneously activated.

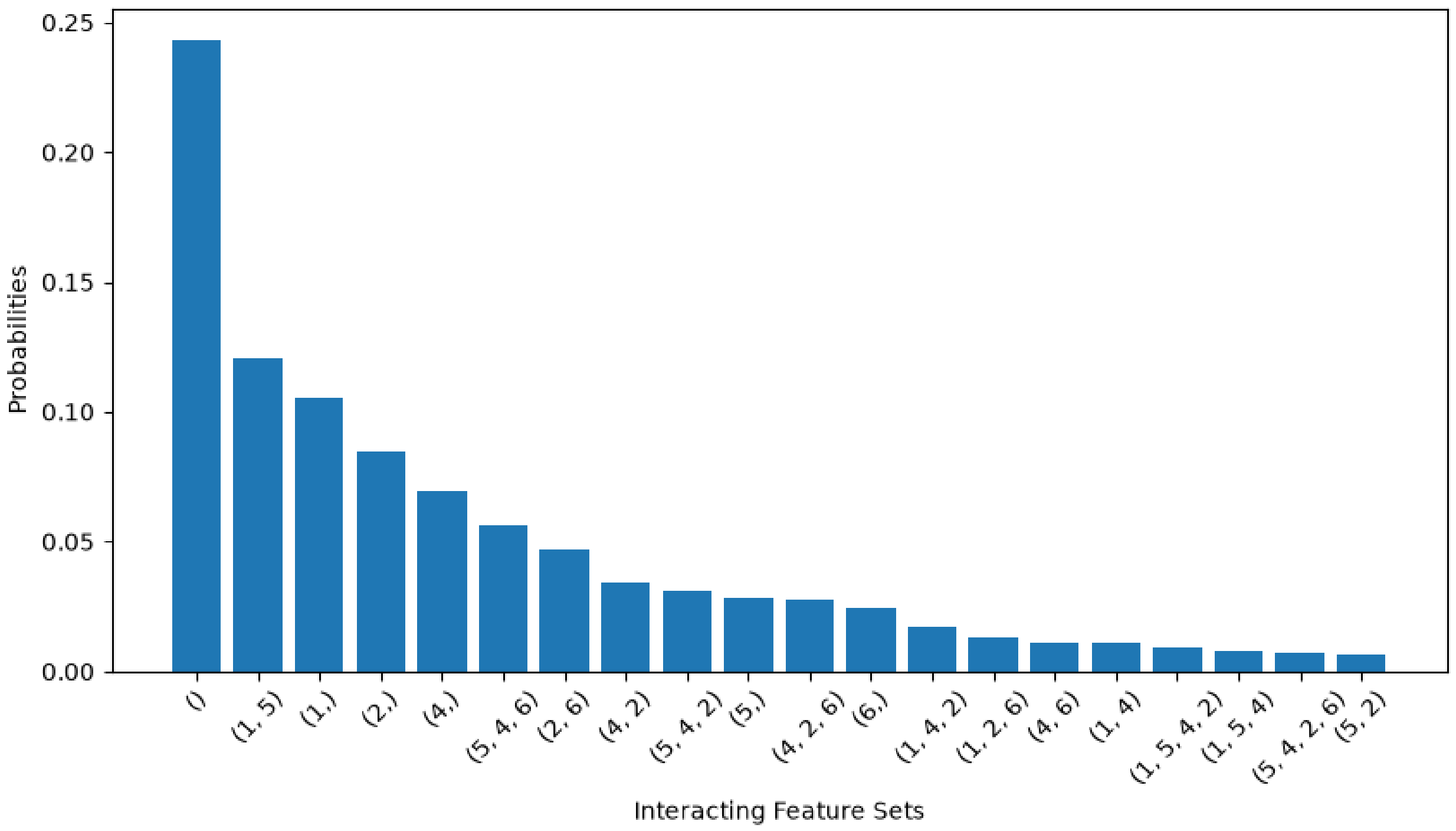

**Figure 2: Explainability in QML.** The top 20 terms in the Fourier expansion of the trained quantum model. The features represent (1) age, (2) prior chemotherapy, (3) metabolic tumor volume, (4) immune checkpoint cycles, (5) viral load, (6) tumor mutational burden, (7) radiation therapy, (8) microsatellite instability status, (9) blood pressure, and (10) VO2 max. These are then input to a clustering-and-closure procedure to identify interactions which give rise to adverse reactions.

To prepare the data, each feature is discretized by 1 bit, which provides enough precision for this synthetic dataset. The features are then encoded into 10 qubits and one qubit is reserved to read out the 0 or 1 prediction. 80% of the data is used for training while the rest is reserved for validation. A quantum model is then optimized on a simulator to predict the correct class at the output.

Test accuracy reaches 100% as is to be expected since both rules use thresholds of 0.5 for each relevant feature, which coincides exactly with the 1-bit discretization. We note that real clinical data will not behave this way, because decision thresholds will not align with bin edges and outcomes will be noisy, and thus may require more qubits per feature and more robust techniques for reconstructing interactions.

Figure 2 shows the Fourier spectrum of the trained model. Each bar corresponds to a subset S of input features. P(S) is proportional to the squared Fourier coefficient of the model's decision function on S, with $\sum_{S} P(S) = 1$. The spectrum consists of a probability for an empty set which corresponds to the constant term in the Fourier spectrum that reflects the baseline adverse reaction rate.

As can be seen, the spectrum does not output the two embedded rules directly. In the parity (XOR) basis of the Fourier expansion, an AND over $k$ features is spread across all possible subsets of those features. The two-way rule, age AND viral load, therefore appears as feature sets (1, 5), (1) and (5), and similarly for the three-way rule between features 2, 4 and 6. Because either rule can trigger an adverse reaction (rule 1 OR rule 2), the expansion also contains an overlap term spanning all five rule features. That term produces 21 cross terms that mix features from both rules, such as (5, 4, 6), (5, 4, 2) and (1, 4, 2), even though no rule links those features. As theoretically expected, the data thus shows that individual Fourier terms cannot be directly read as AND interactions. Therefore, we further use the clustering-and-closure procedure shown in Figure 3 to postprocess the spectrum to retrieve the original interactions.

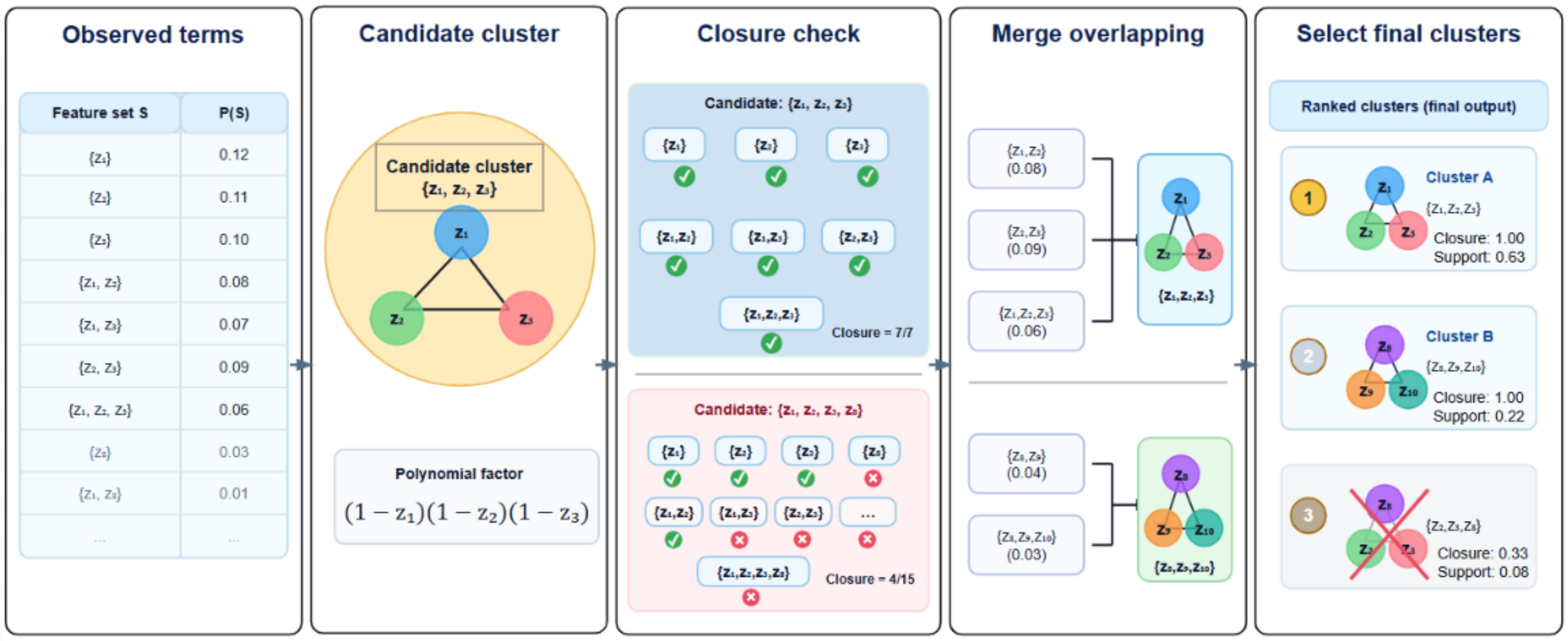

**Figure 3: Clustering-and-closure process to generate consensus hypothetical interactions.** We use the following steps to convert the Fourier spectrum into hypotheses about the interactions driving the model prediction. (i) From the Fourier spectrum, construct a list of active-feature sets with corresponding probabilities. (ii) Construct candidate clusters, the expansion of whose corresponding polynomial factor should contain all non-empty subsets. (iii) Calculate cluster closure as the fraction of expected subsets that are observed, with high closure implying a high likelihood of a real cluster. (iv) Merge overlapping observed sets only when the merged candidate still has strong closure. (v) Rank by structural completeness and probability support, then keep the strongest approximately non-overlapping clusters.

Figure 3 shows the clustering-and-closure procedure which effectively reverses the spreading of the embedded interactions amongst several XOR modes. Each observed term is mapped to its corresponding set of active features and associated with its measured probability, with terms below a prescribed probability threshold discarded as noise. Candidate clusters are then evaluated according to their closure, defined as the fraction of expected singleton, pairwise, and higher-order subsets of a candidate feature set that were present in the observations. Overlapping observed sets are iteratively merged only when the resulting union continues to satisfy the specified closure and pair-coverage criteria, allowing clusters of arbitrary size to be recovered while suppressing spurious combinations. Candidate clusters are subsequently ranked according to their structural completeness and probability support, and approximately non-overlapping clusters are retained as the final solution. This procedure is substantially more efficient than exhaustive enumeration of all possible feature subsets, which scales as $2^n$ for $n$ features, because candidate generation is restricted to observed feature sets and closure-preserving unions thereof. If $m$ observed terms and $c$ candidate clusters are considered, the dominant computational cost arises from candidate comparisons and closure evaluation, scaling approximately as $O(c^2 + cm)$, apart from set-operation costs; although the worst-case number of candidates can still grow exponentially, the closure constraints provide strong pruning in practice when the underlying cluster structure is sparse.

Under this clustering procedure, a genuine AND-type interaction should have closure near 1. The spurious candidate (4, 5, 6) has low closure because two of its required pairwise terms, (4, 5) and (5, 6), are essentially absent from the spectrum. Both recovered modes have closure 1.0, with probabilities of ~0.298 (Mode 1) and ~0.254 (Mode 2) (Table 1). Cluster probabilities depend on where training stops, so we use them to rank candidates rather than as measures of effect size.

| Mode | Features | Closure | Probability |
| --- | --- | --- | --- |
| 1 | (2) prior chemotherapy, (4) immune checkpoint cycles and (6) tumor mutational burden | 1.0 | 0.298 |
| 2 | (1) age, (5) viral load | 1.0 | 0.254 |

**Table 1: Feature interactions recovered by QML explainability.** The clustering-and-closure process produces two sets of feature interactions that lead to the phenotype of an adverse event, which each have full closure with a large relative probability of occurring. This illustrates that the interactions embedded in the synthetic data are recoverable using our approach.

For comparison, we also trained standard classical classifiers using an 80/20 split, with both the original continuous features and the identical 1-bit representation given to the quantum model. On the 1-bit representation, random forests, gradient-boosted trees, and logistic regression with pairwise interaction terms all reached 100% test accuracy, matching the quantum model. On the continuous features, gradient boosting and random forests reached 99.5% and 98.7%, respectively. Random-forest permutation importance identified the five rule features, with importance values of approximately 0.21 for age and viral load, 0.09 for prior chemotherapy, checkpoint cycles, and tumor mutational burden, and near zero for the remaining features. A depth-4 decision tree reproduced both rules as decision paths. As these methods are effective on this synthetic dataset, we anticipate that they can also be used on real clinical trial studies for comparative benchmarking.

The important takeaway from this proof-of-concept exercise is that the Red Cedar QML workflow successfully recovered multiple non-linear, high-order interactions driving a phenotype. Though not within the scope of this exercise, we anticipate that planned quantum hardware improvements will enable this workflow to scale in interaction order and number of candidate features that is beyond the computational tractability of purely classical methods [17-19].

## Future Work

The importance of patient selection to trial success is a strong motivation for extending this work to clinical trials. Only about 8% of drug programs entering Phase I reach approval, and roughly 3–5% in oncology [17]. Programs using biomarkers to select patients have approximately twice the likelihood of approval [18], with higher success rates reported across nearly all oncology disease groups [19]. Patient subgroups that benefit from a therapy, or experience adverse reactions, may be defined by combinations of clinical and molecular features rather than individual markers. Identifying such combinations becomes increasingly difficult as the number of features and potential interactions grows. These challenges motivate investigating whether the Red Cedar framework can identify meaningful interactions in real clinical trial data, particularly as quantum computing capabilities continue to advance [20-22].

An example of an immediate proposed application is a retrospective analysis of early severe hematologic toxicity among participants in the Targeted Agent and Profiling Utilization Registry (TAPUR) study who were treated with olaparib [23]. TAPUR assigns patients by genomic alteration rather than tumor histology, allowing BRCA1/2- and ATM-altered cohorts across pancreatic, prostate, colorectal, lung, and other solid tumors to be considered together. This provides a mechanistically related but histologically diverse population for investigating higher-order feature interactions.

Published cohorts report treatment-related Grade 3–5 serious hematologic adverse events (AEs) in approximately 17–30% of patients, with anemia, neutropenia, and thrombocytopenia as the predominant events with the range being drug-regimen-dependent [24,25]. Independent pharmacovigilance data indicate that approximately 81% of PARP-inhibitor hematologic AEs occur within the first three months of treatment [26]. These findings support investigating early-onset hematologic toxicity as a potential endpoint for the proposed analysis.

The study would apply Red Cedar's predictive and explainability methods to investigate combinations of clinical and molecular features associated with these adverse events. Performance and interaction discovery would be benchmarked against established classical models using both the original feature representation and the same binary representation provided to the quantum model. If the TAPUR analysis identifies stable, prespecified interactions, a separately approved study using Massive Bio real-world data could investigate whether those findings generalize to another patient population. NCI-MATCH and ComboMATCH represent additional possible research directions, each requiring separate scientific questions and approvals.

### *Limitations*

Beyond the small, deterministic, and classically easy nature of the synthetic task, the present work does not establish clinical validity, biological mechanism, generalization to high-dimensional omics, efficient quantum search, hardware utility, or quantum advantage. Compression may discard clinically important information; discretization can create structural artifacts; interaction explanations may be non-unique or off support; and simulator behavior may not survive finite shots, noise, or hardware constraints. The proposed retrospective analysis will additionally face limited event counts, cohort and assay heterogeneity, missingness, temporal ascertainment, and the need for independent validation.

## Conclusion

In this study, we demonstrated the ability of the QML techniques used within the Red Cedar framework to identify feature interactions in synthetic clinical trial datasets with known outcome rules. By training a predictive model and then applying the framework's explainability and clustering methods, we were able to recover the feature relationships embedded in the data. These results demonstrate that the approach can go beyond predicting outcomes to generate hypotheses about the combinations of features that may explain those predictions.

We believe these results provide a strong basis for extending this work to real clinical trial data. Accordingly, as discussed in the Future Work section, the next step is to apply the Red Cedar framework to TAPUR clinical trial data to investigate whether meaningful higher-order interactions can be identified in a more complex clinical setting. If successful, this could lead to further studies using broader clinical datasets, such as those available through Massive Bio.

## Declarations and reproducibility requirements

**Ethics and governance.** This Perspective reports synthetic data only and does not itself report human-participant research. Every subsequent patient-level study requires its own data-owner approval, consent assessment, and institutional or IRB determination.

**Data and code.** Can be made available upon request.

**Author contributions.** A.L.-B. and S.J. conceived the article. S.J. implemented the POC study. M.K. and T.L. contributed writing.

**Funding and competing interests.** This work received no specific grant from any funding agency in the public, commercial, or not-for-profit sectors; Cascade Quantum supported the synthetic experiment with internal resources. A.L.-B. is a co-founder and the Chief Medical AI Officer of Massive Bio, Inc., an oncology clinical trial matching company that uses artificial intelligence, and holds equity in the company. Massive Bio is identified in this article as a possible partner for a future, separately governed real-world-data study, and clinical trial matching is among the use cases discussed. A.L.-B. also serves as a volunteer Champion of the ASCO Artificial Intelligence Community of Practice; this article does not represent the views of ASCO, and no endorsement by ASCO or the TAPUR Study team is implied. M.K., T.L. and S.J. are affiliated with Cascade Quantum, which develops the Red Cedar framework described in this article, and are authors of the preprints on which the framework is based [2–4]; M.K., T.L. and S.J. hold equity in Cascade Quantum and are inventors on patent applications covering the methods described. The authors declare no other competing interests.